\documentclass{article}
\usepackage[T1]{fontenc}
\usepackage[utf8]{inputenc}
\usepackage{ismir}
\usepackage{amsmath,amssymb,textcomp,tabularx,array,cite,url,arydshln}
\usepackage{graphicx}
\graphicspath{{fig/}}
\usepackage{booktabs}
\usepackage{multirow}

\newcolumntype{C}{>{\centering\arraybackslash}X}
\newcommand{\ours}{Pianoid}

\title{Pianoid: 3D Pianist Body Motion Generation from MIDI}

\oneauthor
  {Joonhyung Bae \qquad Juhan Nam}
  {KAIST\\{\tt\small \{jh.bae, juhan.nam\}@kaist.ac.kr}}

\def\authorname{J. Bae and J. Nam}

\begin{document}

\maketitle

\begin{abstract}
Pianist performance is a full-body activity, with torso sway, shoulder lift, and head tilt conveying expression alongside the notes. Yet computational models of pianist body motion have so far addressed only hands or 2D upper bodies. We present \textbf{\ours{}}\footnote{Project page with code, pretrained checkpoints, analysis scripts, expert-study prompts, and an audio-synced interactive comparison of the 12 non-expert 2AFC clips against ground truth and all baselines, \url{https://joonhyungbae.github.io/pianoid/}.}, the first 3D 26-joint pianist body motion system from MIDI. \ours{} is a four-stage hybrid pipeline whose body partition and diffusion placement are derived from a coupling analysis of the MOSA performance corpus.
MPJPE (Mean Per Joint Position Error) rewards the near-static collapse of mean-regressed baselines. To surface this failure mode we report per-axis expressiveness ratios aggregated as $\Delta_1$, validated by a dual perceptual study (non-expert $N{=}28$, expert $N{=}9$). Non-expert viewers prefer \ours{} over every baseline and ablation, while still preferring the ground truth. Experts attribute the residual gap to fine timing and articulation rather than under-expression. 
\ours{} establishes note-level pianist body motion as a tractable MIR task via data-derived hierarchical modeling with selective diffusion.
\end{abstract}

\section{Introduction}\label{sec:introduction}

When you watch a pianist perform, the music you hear is inseparable from what you see. The torso sways on a climactic chord, the shoulders lift before a leap, and small postural resets punctuate the spaces between phrases.
Visual expression is critical for conveying musical ideas to the audience~\cite{davidson1993visual}.
Prior work has shown that expressive pianists increase torso sway and head rotation in synchronization with musical phrasing~\cite{turner2025impact}, and that audiences perceive performances as more expressive when body motion is visible.

Yet computational models of pianist body motion have remained underexplored.
Data-driven work has focused on hand/finger motion~\cite{gan2025pianomotion10m,wang2024furelise,liu2025separate}, or used limited body models (e.g., 2D, 8 upper-body joints)~\cite{li2018skeleton}.
Other systems condition on audio rather than symbolic music~\cite{shlizerman2018audio}. No prior system has generated \emph{3D full-body} pianist motion from MIDI.

To address this gap, we present \ours{}, the first system that generates 3D 26-joint full-body pianist motion from MIDI. Our input is the pitch and note-on/off events from MOSA (Music mOtion with Semantic Annotation)~\cite{huang2024mosa}, without per-note velocity (dynamics).
\ours{} is a four-stage hybrid pipeline. Stage~1 regresses wrists, Stage~2 generates torso sway, Stage~3 regresses elbows, and Stage~4 regresses the lower body. Stochastic diffusion is reserved for Stage~2 (the single one-to-many sub-problem). The other three stages use deterministic regression. The decomposition and per-stage generators are derived from a computational analysis of music-body coupling on 272 MOSA sequences (all 8 pianists), rather than fixed \emph{a priori}.

That coupling analysis revealed two findings that shape the design. \emph{First}, shoulders couple more tightly to the torso than to the ipsilateral wrist, so we move the shoulder out of the arm chain and into the backbone. This redraws a body-partition convention that prior hierarchical motion models~\cite{zou2024parco,ghosh2021synthesis} adopt to keep the arm (shoulder through wrist) as a single ``arms'' unit. \emph{Second}, deterministic regression collapses to the conditional mean on expressive one-to-many targets such as torso sway, a failure that MPJPE under-penalizes and can even reward. We localize it to Stage~2 and fix it by reserving diffusion for that single sub-problem. To expose what MPJPE hides we report per-axis \emph{expressiveness ratios} (range, speed, jerk), aggregated as a symmetric log deviation $\Delta_1$ that penalizes over- and under-expression equally. A perceptual study with both non-expert viewers ($N{=}28$, 2AFC) and pianist experts ($N{=}9$, thematic interview) complements the quantitative results.

Our contributions are fourfold. First, we deliver the first system to generate 3D 26-joint full-body pianist motion from MIDI alone. Second, we derive a body partition from data that inverts the conventional ``arms'' boundary (F3). Third, we place stochastic diffusion selectively, justified by per-stage one-to-many analysis (K1). Fourth, we introduce per-axis expressiveness ratios aggregated as $\Delta_1$, validated by a dual non-expert/expert perceptual study in which the metric tracks expert judgment where MPJPE inverts the ranking.

\section{Related Work}\label{sec:related}

Prior piano motion generation has remained at hand granularity, splitting into two paradigms.
\emph{Kinematic-based} models predict joint trajectories from mocap data, ranging from Li et al.'s~\cite{li2018skeleton} CNN-LSTM for 2D upper-body skeletons (ISMIR 2018, the closest prior work in body-level scope) to recent large-scale hand diffusion models including PianoMotion10M~\cite{gan2025pianomotion10m}, FürElise~\cite{wang2024furelise}, and S2C~\cite{liu2025separate}, the last introducing dual-stream diffusion for bimanual coordination.
\emph{Physics-based} RL on simulated pianos trains policies for accurate key contact, including RoboPianist~\cite{robopianist2023} and follow-ups~\cite{qian2025pianomime,huang2025pandoradiffusionpolicylearning}, but produces robot-like motion that prioritizes task success over expressiveness.
Audio-driven body synthesis exists~\cite{shlizerman2018audio} but does not condition on symbolic music.
Li et al.'s 2D/8-joint subjective evaluation reported no significant difference from real motion on 75\% of pieces, suggesting low-dimensional pianist motion approaches subjective ceiling. \ours{} targets the harder 3D/26-joint setting where this ceiling is not yet attained, beyond the hand-only, 2D/8-joint, and audio-conditioned scopes of prior work.

Music-conditioned full-body motion has been explored in adjacent settings. Dance-to-motion methods~\cite{tseng2023edge,siyao2022bailando,li2021ai} generate free-form full-body movement conditioned on audio. They lack piano-specific biomechanical constraints (seated pose, keyboard reach) and target aesthetic choreography rather than note-level control.
Motion diffusion models~\cite{tevet2023human} provide the core generative machinery we adopt for Stage~2. Stochastic sampling from a learned distribution is the standard remedy when deterministic regression collapses to the conditional mean on one-to-many targets. Recent extensions (MoFusion~\cite{dabral2023mofusion}, MotionGPT~\cite{jiang2023motiongpt}, PriorMDM~\cite{shafir2024priormdm}, GMD~\cite{karunratanakul2023gmd}, and OmniControl~\cite{xie2024omnicontrol}) improve controllability through learned representations (tokenization, latent priors) or spatial guidance signals, but remain monolithic. None decomposes the target body hierarchically according to data-driven coupling structure. None addresses cross-stage distribution shift either, since no cascade is exposed. Our Single-Stage MDM$+$zs ablation (\secref{sec:experiments}) isolates what the decomposition adds on top of this machinery, since it retains every Stage~2 component in one monolithic model and still under-expresses on every axis.
Hierarchical body decomposition has been explored in text-to-motion, notably by ParCo~\cite{zou2024parco} and Ghosh et al.~\cite{ghosh2021synthesis}. Both partition the body so that arms (shoulder$+$elbow$+$wrist) form a unit separate from the torso. ParCo explicitly credits this partition to the SMPL/MMM kinematic trees rather than to data. Our partition is instead \emph{derived from empirical coupling statistics} that place shoulders with the torso rather than with the arms (F3). A fixed taxonomy would miss this regrouping.
Across these strands, no prior system applies a data-driven hierarchical decomposition to 3D full-body pianist motion from MIDI. \ours{} addresses this combination.

Performance science has long linked visual motion to musical expression. Audiences judge expressiveness from body motion~\cite{davidson1993visual}, ``ancillary gestures'' convey intention beyond sound production~\cite{wanderley2002quantitative}, and pianists' movements encode motor planning and anticipation~\cite{palmer1997music}, expressive intention and structure~\cite{thompson2012exploring}, phrase boundaries~\cite{macritchie2013space}, and expressive timing~\cite{goebl2013interpretation}. Experienced pianists also show greater torso and head motion when playing expressively~\cite{turner2025impact}. These studies are largely descriptive or limited in scale. \secref{sec:analysis} extends them computationally across all 8 MOSA pianists, with each finding mapped to a specific pipeline decision in \ours{}.

\section{Design Rationale: Music-Body Coupling}\label{sec:analysis}

We analyze 272 sequences from MOSA (8 pianists, 60\,fps, 26 joints, Henle Verlag difficulty grades 3--8) to characterize how symbolic music drives the pianist's body. Several phenomena below have prior qualitative documentation in performance science~\cite{palmer1997music,furuya2013flexibility}.

\emph{Correlation protocol.} All coupling statistics are Pearson correlations on raw per-axis joint-coordinate series, without filtering or detrending. For F3 we pool a piece's performer trajectories along time and average $|r|$ over the $24$ shoulder--torso pairs ($2$ shoulders $\times$ $4$ torso markers $\times$ $3$ axes) and the $6$ ipsilateral shoulder--wrist pairs ($2$ sides $\times$ $3$ axes), taking absolute values because the sign of a coordinate correlation tracks marker laterality rather than coupling strength. Cascade statistics (F2, F6) use the lateral axis, where torso sway lives. To separate biomechanical coupling from shared musical drive, wrist$\to$C7 is recomputed after linearly residualizing both series on the per-frame MIDI pitch centroid. F4 and F5 are Benjamini--Hochberg corrected, all numbers use the full 272 sequences, and every F1--F6 effect replicates in sign on train-only performers (yp01--yp05), ruling out test-set leakage.

\tabref{tab:correlations} lists the raw inter-joint correlations, and \tabref{tab:findings} consolidates the six analysis findings (F1--F6) and three additional kinematic observations (K1--K3) with their pipeline implications. The decisive finding (F3) is that shoulders couple more tightly to the torso (piece-mean $|r|$ $0.65$--$0.87$, mean $0.81$) than to the ipsilateral wrist ($0.25$--$0.48$, mean $0.37$). Per-piece direction (24 shoulder--torso vs 6 shoulder--wrist axis pairs each, two-sided binomial sign test) favors torso on $14/14$ pieces ($p{=}1.2\text{e-}4$). This inverts the SMPL/MMM-inherited ``arms'' partition that prior hierarchical motion synthesizers~\cite{zou2024parco,ghosh2021synthesis} adopt, which keeps shoulder$+$elbow$+$wrist as a single unit. We move shoulders into the torso group, aligned with Bernstein's coordinative-structures hypothesis~\cite{bernstein1967}, and let it drive our Stage~2 backbone.

The other findings group into three themes. In the biomechanical cascade (F2, F6), wrist-driven torso lean survives pitch partialling ($r{=}0.65$) and spine lateral anticipates keystroke by ${\sim}65$\,ms~\cite{palmer1997music}, prescribing the hands$\to$body direction.

Hierarchical divergence (F1, F4, F5) appears as a $6\times$ motion-variance range across parts and as opposite density responses (wrist $+17\%$ vs.\ head $-16\%$, consistent with Furuya's trunk-stabilization principle~\cite{furuya2013flexibility}). The parts also require distinct onset-density windows. The wrist--head sign reversal is the critical signal. A single conditioning pathway cannot match opposite responses to the same musical feature. Even a modest divergence (Cohen's $d{\approx}0.29$) suffices to motivate separate streams.

Target-distribution shape (K1--K3) varies. Torso sway is one-to-many, elbow swivel is unimodal, and the lower body passively follows the spine. Together these dictate the four-stage split, diffusion placement, and cascade direction.

\begin{table}[t]
\centering
\caption{Inter-body-part Pearson $r$, mean over 272 sequences. Slashes denote variants (L/R hands for wrist--lateral, raw vs MIDI-partialled $\mid$MIDI for wrist--C7). Bold rows show per-piece $|r|$ ranges across the 14 pieces.}
\label{tab:correlations}
\footnotesize
\setlength{\tabcolsep}{4pt}
\begin{tabular}{@{}llc@{}}
\toprule
Signal pair & Type & $r$ \\
\midrule
MIDI pitch -- Wrist lateral & Musical & $0.37$/$0.44$ \\
MIDI pitch -- Spine C7 & Musical & $0.100$ \\
Wrist -- C7 (raw / $\mid$MIDI) & Biomech. & $0.658$ / $0.652$ \\
Head -- C7 / Spine -- Pelvis & Rigid/Post. & $0.941$ / $0.861$ \\
Wrist -- Elbow & Geometric & $0.946$ \\
\textbf{Shoulder -- Torso} & \textbf{Anatomical} & $\mathbf{0.65}$--$\mathbf{0.87}$ \\
\textbf{Shoulder -- Wrist} & Functional & $0.25$--$0.48$ \\
\bottomrule
\end{tabular}
\end{table}

\begin{table}[t]
\centering
\caption{Analysis findings (F1--F6) and kinematic observations (K1--K3, below dashed line), each with key statistic and pipeline implication.}
\label{tab:findings}
\footnotesize
\setlength{\tabcolsep}{2.5pt}
\renewcommand{\arraystretch}{1.0}
\begin{tabularx}{\columnwidth}{@{}l l X l@{}}
\toprule
 & Finding & Key statistic & $\Rightarrow$ Design \\
\midrule
F1 & Kinematic hierarchy          & wrist $45.9$ / pelvis $7.1$\,mm std ($6\times$)                               & $4$ stages \\
F2 & Biomech cascade              & wrist$\to$C7 $r{=}0.66$ ($\mid$MIDI $0.65$; MIDI$\to$C7 $0.10$)              & S1$\to$S2$\to$S3/S4 \\
F3 & \textbf{Anat.\ dominates func.} & \textbf{shldr-torso $0.65$--$0.87$ vs wrist $0.25$--$0.48$ ($14/14$, $p{=}1.2\text{e-}4$)} & \textbf{S2 w/ backbone} \\
F4 & Wrist/body divergence        & density$\uparrow$: wrist $+17\%$, head $-16\%$ ($d{\approx}0.29$)               & separate W/B \\
F5 & Per-part temporal scales     & wrist $0.5$s / backbone $1.0$s, staccato $d{=}0.38$                           & per-stage od \\
F6 & Anticipation/keystroke       & spine leads $65$\,ms, onset Z-desc.\ $50.6\%$/$47.9\%$ ($\chi^2{=}656$)        & S1 Z log-ratio \\
\cdashline{1-4}
K1 & Torso sway $1$-to-many       & performer variance $9.1\times$                                                & S2 diffusion \\
K2 & Elbow swivel unimodal        & $\pm 12^\circ$                                                                & S3 deterministic \\
K3 & Lower body passive           & spine$\to$pelvis $r{=}0.86$                                                   & S4 FiLM on spine \\
\bottomrule
\end{tabularx}
\end{table}

\section{Model}\label{sec:pipeline}

\begin{figure*}[t]
\centering
\includegraphics[width=1.0\textwidth]{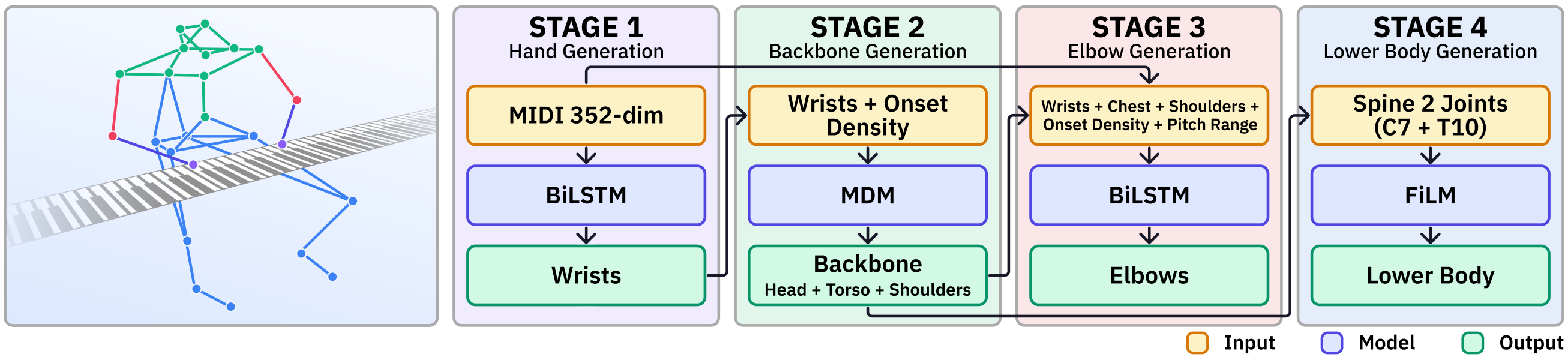}
\caption{\textbf{\ours{} pipeline (4-stage hybrid).} Diffusion is reserved for the one-to-many backbone (Stage~2), with deterministic regression at Stages~1, 3, and 4. The shoulder grouping at Stage~2 follows F3 (\tabref{tab:correlations}).}
\label{fig:pipeline}
\end{figure*}

The \ours{} model adopts a four-stage hybrid pipeline (\figref{fig:pipeline}). Stochastic diffusion is used only for the one-to-many sub-problem (Stage~2 backbone). Deterministic regression handles the constrained or unimodal stages (Stages~1, 3, 4). Stage boundaries, generator choice, and representations are each justified by a specific finding from \secref{sec:analysis}, with the corresponding ablation reported in \secref{sec:ablation}. The stage \emph{order} is likewise read off the analysis rather than chosen. Wrists predict C7 at $r{=}0.66$ while MIDI predicts it at $0.10$ (F2), so the hands must lead the body, and the spine drives the pelvis passively at $r{=}0.86$ (K3), which places the lower body last.

Stage~1 maps MIDI to wrists with a BiLSTM. Concatenated MIDI features (piano roll, onset mask, per-key onset density, duration/IOI ratio, 352-dim) are mapped to wrist positions (6-dim) via a BiLSTM (hidden 512, 6 layers).
Loss combines L1 position and velocity with scale-invariant \emph{log-ratio} losses on Z-axis range and std, which preserve the vertical keystroke signature identified in \secref{sec:analysis} ($50.6\%$ wrist descent at onsets, F6). MPJPE-only minimization collapses wrist-Z range. The Z log-ratio losses recover it at a $10$\,mm MPJPE cost (\tabref{tab:ablation_unified}\,C). This trade-off recurs at Stage~2 with diffusion.

Stage~2 maps predicted wrists and onset density to a \emph{10-joint backbone} (head 4 $+$ torso 4 $+$ shoulders 2, 30-dim total) using a diffusion model (MDM) with per-joint-per-axis z-score target normalization and DDIM sampling at inference.
Two architectural choices, both empirical.

\emph{(i) Grouping shoulders with the backbone} (not with arms) is motivated by the shoulder-torso correlation $0.65$--$0.87$ versus shoulder-wrist $0.25$--$0.48$ (piece-mean $|r|$, \secref{sec:analysis}).
Placing shoulders in the arm stage (the functional grouping that prior work assumed) creates a silent gradient cancellation between shoulder placement and arm-loss gradients that we diagnose in \tabref{tab:ablation_unified}\,B.

\emph{(ii) Diffusion rather than regression.}
Torso sway is a one-to-many mapping. Two performers given the same MIDI and wrist trajectory can produce very different sway trajectories (performer-level variance is $9.1{\times}$ within the dataset).
A deterministic BiLSTM trained on this mapping collapses to the conditional mean. In our experiments, this means ${\sim}34\%$ of GT speed and range ratio ${\sim}0.48$, i.e.,~a near-static upper body.
MDM~\cite{tevet2023human} samples from the learned distribution. At $45$ DDIM steps, it restores expressiveness to ER-range $1.12$, ER-speed $0.92$, and ER-jerk $0.34$. We accept a ${\sim}20$\,mm MPJPE increase as a deliberate trade-off (\tabref{tab:ablation_unified}\,A). MPJPE-minimizing models suppress expressive motion.

Two implementation choices complete the design. \emph{Per-axis z-score target normalization with scale-invariant log-ratio range/std losses} balances learning across axes, since in raw coordinates the high-variance lateral axis dominates and the vertical lift axis under-trains. \emph{DDIM step count} then acts as an expressiveness dial, with fewer steps under-expressing and more over-expressing. Sweeping $10$--$50$ steps on the held-out validation split (34 sequences) leaves $\Delta_1$ flat at $30$/$45$/$50$ (within $0.03$), and a pre-specified $|\ln\,\text{ER-range}|$ tiebreaker selects $45$. All test-set conclusions are robust to defaulting to $30$ (MPJPE $-1.4$\,mm, $\Delta_1$ $-0.02$). The test split (80 sequences) is used only for final reporting.

Stage~3 maps the predicted wrists, chest, and shoulders ($18$-dim spatial), plus onset density and pitch range, to elbow positions (\emph{relative to the predicted ipsilateral shoulder}) via a BiLSTM.
Deterministic regression dominates diffusion here. An MDM under matched architecture and conditioning at the same training compute (\tabref{tab:ablation_unified}\,B last row) reaches $293.9$\,mm MPJPE with $12.25{\times}$ over-expressed jerk. The gap is stable across a DDIM-25/50/100/200 inference sweep ($199$--$306$\,mm). The elbow's swivel angle is unimodal ($\pm 12^\circ$) once wrist and shoulder are fixed, so diffusion's stochastic sampling becomes a liability rather than an asset.

Two fixes distinguish this stage from a naive implementation. \emph{Training against predicted rather than ground-truth shoulders} mitigates the cascade analog of the teacher-forcing gap (cf.\ scheduled sampling~\cite{bengio2015scheduled} and frozen-upstream training in PianoMotion10M~\cite{gan2025pianomotion10m}). On our stack the gap is small (\tabref{tab:ablation_unified}\,B, $3$ seeds), improving anatomical Stage-3 MPJPE by $3.3$\,mm ($86.2{\to}82.9$), neutral under functional, with L/R asymmetry uniformly $<2$\,mm, and we retain it as defensive practice for cascades with less-aligned upstream stages. \emph{Shoulder-relative coordinates} keep shoulders as conditioning input but not as a target, since Stage~2 already produces them. This avoids a silent gradient cancellation in which absolute-shoulder and relative-elbow losses interfere through the shared shoulder term. Light log-ratio range/std losses (weight $0.2$) on the absolute elbow then restore GT-matching temporal dynamics (elbow-only ER-jerk $1.02$).

Stage~4 maps the predicted spine to the lower body via FiLM modulation, taking C7$+$T10 (6-dim) input to 10 lower-body joints.
Onset density and ARIA~\cite{bradshaw2025scaling} features do \emph{not} help here ($+$0.4 and $+$7.0\,mm respectively, \tabref{tab:ablation_unified}\,D). This is consistent with the analysis finding that the seated lower body is nearly static and follows the spine passively rather than responding to musical features. All four stages are evaluated jointly in \secref{sec:experiments}, with per-stage ablations isolating each design choice.

\section{Experiments}\label{sec:experiments}

Our evaluation has three layers. MPJPE provides comparability with prior work. Per-axis expressiveness ratios aggregated as $\Delta_1$ surface the mean-collapse failure mode anticipated by \secref{sec:analysis} (F4 wrist/head divergence, K1 torso 1-to-many), and serve as a sanity check rather than a stand-alone acceptance criterion. The dual perceptual study with non-expert viewers ($N{=}28$, 2AFC) and pianist experts ($N{=}9$, thematic interview) is the final arbiter.

\subsection{Setup}
\label{par:metrics}
MOSA provides 26-joint mocap at 60\,fps over 8 pianists (yp01--yp08), 14 pieces (Henle 3--8), totaling 272 sequences split 158/34/80 train/val/test. The split is performer-disjoint (train yp01--yp05, val yp06, test yp07--yp08), except that for the two hardest pieces (\textit{be1}, \textit{tc1}) yp04/yp05 are routed to test ($12$/$80$ samples) to measure seen-performer unseen-piece generalization, with the remaining $68$/$80$ measuring unseen-performer generalization. MIDI is reconstructed from MOSA note annotations (no per-note velocity, no finger articulation).

We evaluate against three \emph{published} baselines (\tabref{tab:hyperparams}), each re-trained on \ours{}'s training split with its released architecture and original loss and only the conditioning adapted to MIDI. Li2018~\cite{li2018skeleton} is a CNN-LSTM adapted from 2D/8-joint to 3D/26-joint, MDM-adapted~\cite{tevet2023human} is the motion diffusion model with MIDI conditioning, and EDGE-adapted~\cite{tseng2023edge} is the dance diffusion model with MIDI replacing Jukebox. Two \emph{ablation} variants isolate the hierarchy and diffusion contributions. Single-Stage MDM+zs is monolithic but carries all Stage~2 components (per-axis z-score, log-ratio losses, DDIM~$45$), and BiLSTM-on-backbone is a deterministic regressor with the same I/O as Stage~2.

\begin{table}[t]
\centering
\caption{Stage- and baseline-specific hyperparameters. All use AdamW (lr $1\mathrm{e}{-}4$), batch 16, 500 epochs, patience 50, val-MPJPE early stopping. $^\ast$Li2018 uses weight-decay $10^{-8}$. $^\dagger$EDGE uses window 480 frames.}
\label{tab:hyperparams}
\scriptsize
\setlength{\tabcolsep}{4pt}
\begin{tabularx}{\columnwidth}{@{}lCCC@{}}
\toprule
\ours{} stage / baseline & hidden & layers & DDIM \\
\midrule
S1 wrist BiLSTM (ours)      & 512 & 6 & --- \\
S2 backbone MDM (ours)      & 256 & 8 & 45 \\
S3 elbow BiLSTM (ours)      & 256 & 6 & --- \\
S4 lower FiLM (ours)        & 128 & 4 & --- \\
\midrule
Li2018 CNN-LSTM$^\ast$      & 256 & 2 & --- \\
MDM-adapted          & 512 & 8 & 25 \\
EDGE-adapted$^\dagger$ & 256 & 4 & 25 \\
\midrule
Single-Stage MDM+zs (abl.)  & 256 & 8 & 45 \\
BiLSTM-on-backbone (abl.)   & 512 & 6 & --- \\
\bottomrule
\end{tabularx}
\end{table}

Beyond MPJPE, we report metrics that surface the failure modes we diagnose in \secref{sec:pipeline}. We introduce three \emph{per-axis expressiveness ratios} (ER) comparing prediction $\hat{x}^{(a)}_{j,t}$ to GT $x^{(a)}_{j,t}$ along each axis $a\in\{x,y,z\}$, joint-axis-averaged. ER-range is the ratio of per-axis max$-$min, ER-speed the ratio of mean $|\dot{x}^{(a)}|$ (first finite difference at 60\,fps), and ER-jerk the ratio of mean $|\dddot{x}^{(a)}|$ (third finite difference at 60\,fps). All ratios equal $1$ for GT-matched motion, with values below $1$ indicating under-expression and above $1$ over-expression, averaged over the 80 test sequences. Two piano-specific ratios complement these. \emph{WZR} (wrist Z-axis range ratio, $\to 1$) is a keystroke preservation measure, and \emph{AccR} (backbone acceleration ratio, $\to 1$) is the second-derivative analog of ER-speed.

We aggregate the three ER ratios by their symmetric log deviation, $\Delta_1 = \mathrm{mean}|\ln\max(\mathrm{ER}, 10^{-6})|$ (natural log throughout). This formulation ensures over- and under-expression by the same factor (e.g.\ $\mathrm{ER}{=}0.5$ and $\mathrm{ER}{=}2.0$) incur equal penalty. The $10^{-6}$ floor guards against degenerate near-zero motion, and no aggregate ER triggered the clamp on our test set. $\Delta_1$ is intentionally outlier-sensitive. A single axis with $\mathrm{ER}{\gg}1$ inflates it (the elbow-MDM ablation row with ER-jerk $12.25{\times}$ contributes $|\ln|{=}2.5$), so per-axis $|\ln\,\mathrm{ER}|$ values are reported alongside in Tables~\ref{tab:benchmark} and \ref{tab:ablation_unified}. The three $|\ln\,\mathrm{ER}|$ axes are weakly correlated across test sequences (max Pearson $|r|{=}0.26$), so $\Delta_1$ aggregates near-independent dimensions.

$\Delta_1$ is an aggregate sanity check. The 2AFC study (\secref{sec:perceptual}) is the principal statistical test, with per-participant paired Wilcoxon at Holm-adj. $p{<}10^{-10}$ vs.\ all baselines except EDGE ($p{<}0.01$). Baselines are kept monolithic (not injected into our 4-stage architecture). ER metrics are computed at the sequence level on each baseline's test-split inference outputs (\tabref{tab:hyperparams} training). Baseline per-sample outputs were not retained from inference, so the bootstrap CIs in \tabref{tab:benchmark} report \ours{}'s sampling variability descriptively rather than as substitute paired tests.

\subsection{Benchmark Results}

\begin{table}[t]
\centering
\caption{Benchmark on 80 test sequences. MPJPE over 26 joints, ER over 10 backbone joints, all ratios targeting $1$. \textbf{Bold}$=$best, \underline{underline}$=$2nd. Ablations in \tabref{tab:ablation_unified}.}
\label{tab:benchmark}
\footnotesize
\setlength{\tabcolsep}{1.5pt}
\begin{tabularx}{\columnwidth}{@{}lCCCCCCC@{}}
\toprule
Method & MPJPE$\downarrow$ & ER-rng & ER-spd & ER-jrk & WZR & AccR & $\Delta_1{\downarrow}$ \\
\midrule
Li2018$^{\star}$ & \textbf{76.7} & 0.66 & 2.92 & 13.1 & 0.17 & 10.5 & 1.36 \\
MDM-ad. & 88.2 & \underline{0.82} & 0.46 & 0.25 & \underline{0.38} & 0.25 & 0.79 \\
EDGE-ad. & \underline{80.2} & 0.71 & \underline{0.51} & \textbf{0.69} & 0.27 & \textbf{0.54} & \underline{0.46} \\
\midrule
\textbf{\ours{}} & 92.1 & \textbf{1.12} & \textbf{0.92} & \underline{0.34} & \textbf{0.76} & \underline{0.44} & \textbf{0.42} \\
\midrule
\textit{GT} & --- & 1.00 & 1.00 & 1.00 & 1.00 & 1.00 & 0.00 \\
\bottomrule
\end{tabularx}
\vspace{-0.5ex}
{\scriptsize $^\star$Li2018's $13{\times}$GT jerk follows from extending its 2D/8-joint architecture to 3D/26-joint output, not a claim against the original 2D/8-joint setting. Bootstrap $95\%$ CIs for \ours{} ($N{=}80$, $10{,}000$ resamples) are MPJPE $[88.8, 96.6]$, ER-rng $[1.07, 1.16]$, ER-spd $[0.86, 1.00]$, ER-jrk $[0.31, 0.36]$, WZR $[0.71, 0.82]$, AccR $[0.41, 0.47]$, $\Delta_1$ $[0.39, 0.46]$. Baseline per-sample outputs were not retained, so these are descriptive intervals on sampling variability, and significance vs.\ baselines comes from the perceptual study (\secref{sec:perceptual}).}
\end{table}

MPJPE rewards mean-collapse (\tabref{tab:ablation_unified}\,A). Both $\Delta_1$ and the perceptual study (\secref{sec:perceptual}) confirm \ours{}'s higher MPJPE is principled rather than a regression. Li2018's best-MPJPE ($76.7$\,mm) is a near-static collapse (wrist-Z $0.17{\times}$GT, jerk $13{\times}$GT), mirroring our Stage~2 regression ablation (\tabref{tab:ablation_unified}\,A). Li2018 mean-collapses to win MPJPE, and MDM-adapted under-expresses on every ER axis despite stochastic sampling. EDGE is the closest baseline to GT on ER-jerk and AccR, but at $0.69$ and $0.54$ it still under-expresses there and more so on range and speed. All three baselines have $\Delta_1{\geq}0.46$. \ours{} wins outright on $4$ of the $6$ expressiveness metrics (ER-range, ER-speed, WZR, $\Delta_1$). It is runner-up on the other $2$ (ER-jerk and AccR, the two axes where EDGE is closest to GT), reaching $\Delta_1{=}0.42$. Bootstrap CIs do not overlap any baseline on MPJPE, ER-rng, ER-spd, or WZR, while the EDGE $\Delta_1$ CI touches ours at the boundary. Per-participant 2AFC Wilcoxon (\secref{sec:perceptual}) gives Holm-adj $p{<}0.01$ vs.\ EDGE and $p{<}10^{-10}$ vs.\ others.

A \emph{Single-Stage MDM+zs} variant (\tabref{tab:ablation_unified}\,A) applies all Stage~2 components monolithically. It lowers MPJPE to $81.1$\,mm yet under-expresses on every ER axis ($\Delta_1{=}0.71$ vs.\ $0.42$). This confirms that hierarchy supplies expressiveness gains representation alone cannot.

Per-body-part MPJPE tracks the \secref{sec:analysis} coupling hierarchy that the four-stage decomposition targets. Constrained joints (pelvis $47.4$, wrists $64.1$\,mm via S4/S1) are far more predictable than expressively-free ones (head $111.1$\,mm via S2), with mid-tier groups between (torso $79.1$, elbows $82.9$, shoulders $88.0$, legs $88.5$\,mm). Head exceeds shoulder because head std ($33.6$ vs.\ $23.2$\,mm) widens the diffusion posterior, and a deterministic head would lower MPJPE but produce trivial motion (Stage~2 ablation A).

\subsection{Ablation: Analysis-Driven Fixes}
\label{sec:ablation}

\tabref{tab:ablation_unified} presents per-stage ablations (blocks A--D map to \secref{sec:analysis} findings K1, F3, F6, K3). Each surfaces a failure mode MPJPE masks and per-axis ER reveals, confirming MPJPE alone is insufficient. The MPJPE column is on all 26 joints in block~A, on elbows in B, on wrists in C, with pelvis and legs given separately in D.

\emph{(A) Stage~2 backbone (regression vs.\ diffusion).} A deterministic BiLSTM backbone wins MPJPE by $\sim$20\,mm but is near-static ($\Delta_1{=}1.41$). MDM$+$zs at 45 DDIM restores expressiveness ($\Delta_1{=}0.42$). DDIM step count is a continuous expression dial, plateauing at $0.40$/$0.42$/$0.43$ for $30$/$45$/$50$ steps. Selection of $45$ was made on the val split per the pre-specified tiebreaker $|\ln\,\text{ER-range}|$ (\secref{sec:pipeline}). Defaulting to $30$ leaves every conclusion intact.

\emph{(B) Stage~3 elbow.} We ran the 2$\times$2 over $3$ seeds (per-cell std $<1.5$\,mm). Anatomical regrouping is the dominant factor, raising elbow Z-range $10{\times}$ and ER-jerk $4{\times}$ by removing a silent $r{=}{-}0.975$ shoulder-Z / relative-elbow-Z anti-correlation. Predicted-input training improves anatomical MPJPE by $3.3$\,mm ($86.2{\to}82.9$), neutral on functional, with L/R asym $<2$\,mm. The fifth row (MDM at matched compute, $+211$\,mm) confirms diffusion is the wrong inductive bias for unimodal elbow swivel.

\emph{(C) Stage~1 wrist loss (same MPJPE/expressiveness trade-off).} Vanilla L1$+$velocity (v1) yields best MPJPE but collapses wrist-Z range. Speed matching (v2) worsens it, as lateral axes dominate. Only Z-axis log-ratio losses (v3) recover ZRngR~$0.85$ at a $10$\,mm MPJPE cost. MPJPE is insufficient at \emph{every} stage.

\emph{(D) Stage~4 lower body (simpler wins for passive joints).} FiLM on predicted-spine alone reaches $70.7$\,mm. Adding onset density or ARIA~\cite{bradshaw2025scaling} \emph{hurts}, and swapping FiLM for BiLSTM costs $2.0$\,mm. The seated lower body follows the spine passively, so music features add noise.

\begin{table}[t]
\centering
\caption{Per-stage ablation. \textbf{Bold}$=$chosen. Block~B is the $2{\times}2$ over Stage~2 grouping and Stage~3 training scheme, plus an MDM variant.}
\label{tab:ablation_unified}
\footnotesize
\setlength{\tabcolsep}{3pt}
\begin{tabularx}{\columnwidth}{@{}lCCCC@{}}
\toprule
Variant & MPJPE$\downarrow$ & \multicolumn{3}{c}{Block-specific cols} \\
\midrule
\multicolumn{5}{@{}l}{\textbf{(A) Stage 2 backbone.} Cols: ER-rng, ER-spd, ER-jerk.} \\
Monolithic MDM+zs & \underline{81.1} & 0.67 & 0.50 & 0.35 \\
BiLSTM regression  & \textbf{71.8} & 0.48 & 0.34 & 0.09 \\
Hierarchical, 25 DDIM  & 91.8 & 0.88 & 0.68 & 0.26 \\
Hierarchical, 30 DDIM  & 93.5 & 1.16 & 0.90 & 0.39 \\
\textbf{Hierarchical, 45 DDIM (ours)} & 92.1 & \textbf{1.12} & \textbf{0.92} & \textbf{0.34} \\
Hierarchical, 50 DDIM  & 93.4 & 1.12 & 0.83 & 0.37 \\
\midrule
\multicolumn{5}{@{}l}{\textbf{(B) Stage 3 elbow.} Cols: Z-rng, L-R asym (mm), ER-jerk.} \\
Functional, GT-train                & 82.2 & 0.07 & 1.8 & 0.06 \\
Functional, Pred.-train             & 82.4 & 0.02 & 1.4 & 0.07 \\
Anatomical, GT-train                & 86.2 & 0.75 & 0.5 & 0.31 \\
\textbf{Anatomical, Pred.-train (ours)} & \textbf{82.9} & \textbf{0.67} & 0.9 & \textbf{0.25} \\
Anat., Pred.-train, \emph{MDM}      & 293.9 & 6.50 & 14.1 & 12.25 \\
\midrule
\multicolumn{5}{@{}l}{\textbf{(C) Stage 1 wrist loss.} Cols: Z-err, ZRngR, ZStdR.} \\
L1 $+$ velocity               & 52.8 & 19.0 & 0.47 & 0.50 \\
\quad $+$ speed matching       & 52.6 & 19.1 & 0.34 & 0.33 \\
\textbf{\quad $+$ Z log-ratio (ours)} & \textbf{62.6} & 24.9 & \textbf{0.85} & \textbf{0.73} \\
\midrule
\multicolumn{5}{@{}l}{\textbf{(D) Stage 4 lower body.} Cols: Pelvis MPJPE, Legs MPJPE.} \\
Mean-offset baseline          & 316 & 310 & 320 & -- \\
FiLM $+$ ARIA                 & 77.7 & 49.7 & 96.4 & -- \\
FiLM $+$ od                   & 71.1 & 48.9 & 85.8 & -- \\
BiLSTM $+$ od                 & 73.1 & 48.4 & 89.6 & -- \\
\textbf{FiLM spine-only (ours)} & \textbf{70.7} & \textbf{48.5} & \textbf{85.6} & -- \\
\bottomrule
\end{tabularx}
\end{table}

\subsection{Perceptual Evaluation}
\label{sec:perceptual}

A web-based 2AFC study ranks GT, \ours{}, and baselines as 26-joint skeletons over a keyboard plane, synced to audio. Stimuli are $12$ clips per pair-type ($9$ main with \ours{} median MPJPE $m_p{\leq}95$\,mm, $3$ failure with high test MPJPE), spanning Henle grades $3$--$8$ across $12$ pieces and both test performers. Six pair types (GT vs.\ \ours{}, plus \ours{} vs.\ each of MDM-adapted~\cite{tevet2023human}, EDGE-adapted~\cite{tseng2023edge}, Li2018~\cite{li2018skeleton}, and two ablations) yield $72$ trials/participant ($\sim 30$\,min) under a naturalness prompt. Analysis uses Bradley--Terry latent ranking~\cite{bradley1952rank} and a binomial GLMM (per-participant + per-clip random intercepts) with Holm--Bonferroni correction. A parallel expert leg ($N{=}9$ practicing pianists, $10$--$30$\,yr exp., median $17.5$, recruited independently) probes the GT--\ours{} gap with $6$ stratified probes (non-expert 2AFC extremes, MPJPE-best/worst outside non-expert set, anticipatory motion~\cite{palmer1997music,goebl2013interpretation}, phrase release~\cite{macritchie2013space}), with full prompts on the project page. MPJPE-extreme and anticipation/phrase-release probes were blinded to non-expert results, and stratification was fixed before any expert response, ruling out post-hoc cherry-picking. First author coded inductively~\cite{braun2006using} with advisor review (investigator triangulation), and four themes saturated by the seventh session~\cite{braun2013successful,malterud2016sample,hennink2022sample}.

Twenty-eight non-expert participants ($19$ with prior piano lessons, $9$ amateur-level, none professional pianists) plus $2$ partial sessions yielded $n{=}313$--$315$ trials per pair-type. \ours{} beats every non-GT condition. Preference rates are $93.3\%$ vs.\ MDM, $91.1\%$ vs.\ BiLSTM, $94.9\%$ vs.\ Li2018, $89.5\%$ vs.\ EDGE, and $87.2\%$ vs.\ single-stage MDM$+$zs (Holm-adj. GLMM, $p{<}0.001$). Bradley--Terry places \ours{} ($-1.28$) between GT ($0$) and all baselines/ablations ($-3.20$ to $-4.19$). GT wins $78.3\%$ head-to-head. Krippendorff $\alpha{=}0.43$, in line with reported ranges for subjective perceptual tasks~\cite{wong2021cross}. Per-baseline preference exceeds $0.87$ across four GLMM/bootstrap sensitivity variants.

Expert participants ($N{=}9$) surface four themes, ordered by agreement. The dominant theme T2 ($7/9$) is lost anticipation before sforzando attacks together with absent vertical wrist articulation on repeated octaves. T3 ($5/9$) is mistimed trunk drift on lyrical probes, a phase rather than amplitude deficit (\ours{}'s trunk carries $2.22{\times}$ GT energy). At lower agreement, T4 ($4/9$) is an attentional-anchor split (non-experts watch trunk/head, experts watch wrist/gaze/elbow), and T1 ($3/9$) is hidden signatures (absent gaze, elbow rigidity). Motion-spectrum analysis corroborates T2 (wrist $8$--$25$\,Hz energy ratio $0.03$) and T3 (trunk-audio $2$\,Hz cross-correlation, GT wins $5/6$ at $p{=}0.11$, underpowered at $n{=}6$).

$\Delta_1$'s strongest evidence is the two MPJPE-extreme probes, where joint-position error and expert judgment dissociate. $7/9$ experts reject the MPJPE-best clip ($62.7$\,mm) citing T2, while $5/9$ accept the MPJPE-worst one ($180$\,mm). $\Delta_1$ orders the pair as experts do ($0.58$ against $0.60$) where MPJPE inverts the ranking.

\section{Discussion and Conclusion}\label{sec:conclusion}

\ours{} demonstrates two transferable principles for music-conditioned motion synthesis. The first is data-driven body partition. F3's anatomical regrouping inverts the SMPL/MMM ``arms'' partition that prior hierarchical motion synthesizers inherit, restoring elbow Z-range $10{\times}$ over the functional partition. The second is selective stochastic generation, with diffusion reserved only for the one-to-many torso sway and deterministic regression elsewhere. The resulting MPJPE trade is principled. MPJPE rewards mean-collapse, which $\Delta_1$ exposes. Non-expert viewers ($N{=}28$, $87$--$95\%$) and pianist experts ($N{=}9$) confirm the trade. Experts localize the residual GT gap to phase mistiming. $\Delta_1$, unlike MPJPE, orders the MPJPE-extreme probe pair as experts do.

Both principles should transfer to domains with similar structure. Violin bowing (one-to-many phrasing under fixed pitch), drumming (constrained targets with expressive elaboration), and conducting (free upper body on score) are natural candidates, and $\Delta_1$ transfers wherever expressive synthesis risks mean-collapse.

\emph{Limitations.} Evaluation is single-corpus (MOSA, Western classical, 8 pianists), so the two principles are demonstrated rather than shown to generalize, and unseen-piece results rest on $12/80$ samples. Per-note velocity is not annotated, which likely explains the residual sforzando deficit and means the Stage~2 sampler supplies dynamics the conditioning never specifies. We ablate grouping and generator per stage but do not sweep alternative stage orders or partitions, so the split is justified rather than proven optimal.

Data-derived body partition with selective diffusion makes 3D pianist body motion from MIDI a tractable MIR target.

\section{Ethics Statement}\label{sec:ethics}

Both user studies were conducted with informed consent and approved by the KAIST Institutional Review Board (KAISTIRB-2025-75). Non-expert 2AFC participants ($N{=}28$) and expert interview participants ($N{=}9$) provided explicit consent at session start and were compensated for their time. Ground-truth motion is drawn from the public MOSA corpus~\cite{huang2024mosa} under its release terms. The corpus covers professional musicians who consented to open research use.

Our model operates at the note level without identity conditioning, but the hierarchical architecture could be adapted for unconsented pianist impersonation. We therefore do not pursue identity-conditioned extensions. MOSA covers Western classical repertoire by conservatory-trained professionals. Expressiveness claims should not be assumed to generalize to non-Western, amateur, or improvisatory traditions. Deployment in production educational or assistive contexts should await broader-corpus follow-up.

\bibliography{ISMIRtemplate}

@inproceedings{liu2025separate,
  title={Separate to Collaborate: Dual-Stream Diffusion Model for Coordinated Piano Hand Motion Synthesis},
  author={Liu, Zihao and Ou, Mingwen and Xu, Zunnan and Huang, Jiaqi and Han, Haonan and Li, Ronghui and Li, Xiu},
  booktitle={Proceedings of the 33rd ACM International Conference on Multimedia},
  pages={9743--9752},
  year={2025},
  doi={10.1145/3746027.3755097}
}

@inproceedings{tevet2023human,
  title={Human Motion Diffusion Model},
  author={Tevet, Guy and Raab, Sigal and Gordon, Brian and Shafir, Yonatan and Cohen-Or, Daniel and Bermano, Amit H.},
  booktitle={International Conference on Learning Representations (ICLR)},
  year={2023}
}

@inproceedings{li2021ai,
  title={{AI} Choreographer: Music Conditioned {3D} Dance Generation With {AIST++}},
  author={Li, Ruilong and Yang, Shan and Ross, David A. and Kanazawa, Angjoo},
  booktitle={Proceedings of the IEEE/CVF International Conference on Computer Vision (ICCV)},
  pages={13401--13412},
  year={2021}
}

@inproceedings{tseng2023edge,
  title={{EDGE}: Editable Dance Generation From Music},
  author={Tseng, Jonathan and Castellon, Rodrigo and Liu, C. Karen},
  booktitle={Proceedings of the IEEE/CVF Conference on Computer Vision and Pattern Recognition (CVPR)},
  pages={448--458},
  year={2023}
}

@inproceedings{siyao2022bailando,
  title={Bailando: {3D} Dance Generation by Actor-Critic {GPT} With Choreographic Memory},
  author={Siyao, Li and Yu, Weijiang and Gu, Tianpei and Lin, Chunze and Wang, Quan and Qian, Chen and Loy, Chen Change and Liu, Ziwei},
  booktitle={Proceedings of the IEEE/CVF Conference on Computer Vision and Pattern Recognition (CVPR)},
  pages={11050--11059},
  year={2022}
}

@article{davidson1993visual,
  title={Visual perception of performance manner in the movements of solo musicians},
  author={Davidson, Jane W.},
  journal={Psychology of Music},
  volume={21},
  number={2},
  pages={103--113},
  year={1993},
  publisher={Sage Publications},
  doi={10.1177/030573569302100201}
}

@article{turner2025impact,
  title={Impact of expressive intentions on upper-body kinematics in two expert pianists},
  author={Turner, Craig and Mailly, Robin and Dal Maso, Fabien and Verdugo, Felipe},
  journal={Frontiers in Psychology},
  volume={15},
  pages={1504456},
  year={2025},
  publisher={Frontiers Media SA},
  doi={10.3389/fpsyg.2024.1504456}
}

@inproceedings{gan2025pianomotion10m,
  title={{PianoMotion10M}: Dataset and Benchmark for Hand Motion Generation in Piano Performance},
  author={Gan, Qijun and Wang, Song and Wu, Shengtao and Zhu, Jianke},
  booktitle={International Conference on Learning Representations (ICLR)},
  year={2025},
  note={Spotlight; arXiv:2406.09326}
}

@inproceedings{wang2024furelise,
  title={{F\"urElise}: Capturing and Physically Synthesizing Hand Motion of Piano Performance},
  author={Wang, Ruocheng and Xu, Pei and Shi, Haochen and Schumann, Elizabeth and Liu, C. Karen},
  booktitle={SIGGRAPH Asia 2024 Conference Papers},
  series={SA '24},
  articleno={77},
  numpages={11},
  location={Tokyo, Japan},
  publisher={Association for Computing Machinery},
  address={New York, NY, USA},
  isbn={9798400711312},
  year={2024},
  doi={10.1145/3680528.3687703}
}

@inproceedings{li2018skeleton,
  title={Skeleton Plays Piano: Online Generation of Pianist Body Movements from {MIDI} Performance},
  author={Li, Bochen and Maezawa, Akira and Duan, Zhiyao},
  booktitle={Proceedings of the 19th International Society for Music Information Retrieval Conference (ISMIR)},
  pages={218--224},
  year={2018}
}

@inproceedings{shlizerman2018audio,
  title={Audio to Body Dynamics},
  author={Shlizerman, Eli and Dery, Lucio and Schoen, Hayden and Kemelmacher-Shlizerman, Ira},
  booktitle={Proceedings of the IEEE Conference on Computer Vision and Pattern Recognition (CVPR)},
  pages={7574--7583},
  year={2018}
}

@inproceedings{zou2024parco,
  title={{ParCo}: Part-Coordinating Text-to-Motion Synthesis},
  author={Zou, Qiran and Yuan, Shangyuan and Du, Shian and Wang, Yu and Liu, Chang and Xu, Yi and Chen, Jie and Ji, Xiangyang},
  booktitle={European Conference on Computer Vision (ECCV)},
  pages={126--143},
  year={2024},
  organization={Springer}
}

@inproceedings{dabral2023mofusion,
  title={{MoFusion}: A Framework for Denoising-Diffusion-Based Motion Synthesis},
  author={Dabral, Rishabh and Mughal, Muhammad Hamza and Golyanik, Vladislav and Theobalt, Christian},
  booktitle={Proceedings of the IEEE/CVF Conference on Computer Vision and Pattern Recognition (CVPR)},
  pages={9760--9770},
  year={2023}
}

@inproceedings{jiang2023motiongpt,
  title={{MotionGPT}: Human Motion as a Foreign Language},
  author={Jiang, Biao and Chen, Xin and Liu, Wen and Yu, Jingyi and Yu, Gang and Chen, Tao},
  booktitle={Advances in Neural Information Processing Systems (NeurIPS)},
  year={2023}
}

@inproceedings{shafir2024priormdm,
  title={Human Motion Diffusion as a Generative Prior},
  author={Shafir, Yoni and Tevet, Guy and Kapon, Roy and Bermano, Amit H.},
  booktitle={International Conference on Learning Representations (ICLR)},
  year={2024}
}

@inproceedings{karunratanakul2023gmd,
  title={Guided Motion Diffusion for Controllable Human Motion Synthesis},
  author={Karunratanakul, Korrawe and Preechakul, Konpat and Suwajanakorn, Supasorn and Tang, Siyu},
  booktitle={Proceedings of the IEEE/CVF International Conference on Computer Vision (ICCV)},
  pages={2151--2162},
  year={2023}
}

@inproceedings{xie2024omnicontrol,
  title={{OmniControl}: Control Any Joint at Any Time for Human Motion Generation},
  author={Xie, Yiming and Jampani, Varun and Zhong, Lei and Sun, Deqing and Jiang, Huaizu},
  booktitle={International Conference on Learning Representations (ICLR)},
  year={2024}
}

@article{huang2024mosa,
  title={{MOSA}: Music Motion With Semantic Annotation Dataset for Cross-Modal Music Processing},
  author={Huang, Yu-Fen and Moran, Nikki and Coleman, Simon and Kelly, Jon and Wei, Shun-Hwa and Chen, Po-Yin and Huang, Yun-Hsin and Chen, Tsung-Ping and Kuo, Yu-Chia and Wei, Yu-Chi and Li, Chih-Hsuan and Huang, Da-Yu and Kao, Hsuan-Kai and Lin, Ting-Wei and Su, Li},
  journal={IEEE/ACM Transactions on Audio, Speech, and Language Processing},
  volume={32},
  pages={4157--4170},
  year={2024},
  publisher={IEEE},
  doi={10.1109/TASLP.2024.3407529}
}

@inproceedings{bradshaw2025scaling,
  title={Scaling Self-Supervised Representation Learning for Symbolic Piano Performance},
  author={Bradshaw, Louis and Spangher, Alexander and Fan, Honglu and Biderman, Stella and Colton, Simon},
  booktitle={Proceedings of the 26th International Society for Music Information Retrieval Conference (ISMIR)},
  year={2025},
  note={arXiv:2506.23869}
}

@inproceedings{bengio2015scheduled,
  title={Scheduled Sampling for Sequence Prediction with Recurrent Neural Networks},
  author={Bengio, Samy and Vinyals, Oriol and Jaitly, Navdeep and Shazeer, Noam},
  booktitle={Advances in Neural Information Processing Systems (NeurIPS)},
  year={2015}
}

@article{bradley1952rank,
  title={Rank Analysis of Incomplete Block Designs: I. The Method of Paired Comparisons},
  author={Bradley, Ralph Allan and Terry, Milton E.},
  journal={Biometrika},
  volume={39},
  number={3/4},
  pages={324--345},
  year={1952},
  publisher={Oxford University Press},
  doi={10.1093/biomet/39.3-4.324}
}

@article{palmer1997music,
  title={Music performance},
  author={Palmer, Caroline},
  journal={Annual Review of Psychology},
  volume={48},
  number={1},
  pages={115--138},
  year={1997},
  publisher={Annual Reviews},
  doi={10.1146/annurev.psych.48.1.115}
}

@article{furuya2013flexibility,
  title={Flexibility of movement organization in piano performance},
  author={Furuya, Shinichi and Altenm{\"u}ller, Eckart},
  journal={Frontiers in Human Neuroscience},
  volume={7},
  pages={173},
  year={2013},
  publisher={Frontiers},
  doi={10.3389/fnhum.2013.00173}
}

@inproceedings{wanderley2002quantitative,
  title={Quantitative Analysis of Non-obvious Performer Gestures},
  author={Wanderley, Marcelo M.},
  booktitle={Gesture and Sign Language in Human-Computer Interaction (GW 2001)},
  editor={Wachsmuth, Ipke and Sowa, Timo},
  series={Lecture Notes in Computer Science},
  volume={2298},
  pages={241--253},
  year={2002},
  publisher={Springer},
  doi={10.1007/3-540-47873-6_26}
}

@article{goebl2013interpretation,
  title={Temporal Control and Hand Movement Efficiency in Skilled Music Performance},
  author={Goebl, Werner and Palmer, Caroline},
  journal={PLOS ONE},
  volume={8},
  number={1},
  pages={e50901},
  year={2013},
  publisher={Public Library of Science},
  doi={10.1371/journal.pone.0050901}
}

@article{thompson2012exploring,
  title={Exploring relationships between pianists' body movements, their expressive intentions, and structural elements of the music},
  author={Thompson, Marc R. and Luck, Geoff},
  journal={Musicae Scientiae},
  volume={16},
  number={1},
  pages={19--40},
  year={2012},
  publisher={SAGE Publications},
  doi={10.1177/1029864911423457}
}

@article{macritchie2013space,
  title={Inferring musical structure through bodily gestures},
  author={MacRitchie, Jennifer and Buck, Bryony and Bailey, Nicholas J.},
  journal={Musicae Scientiae},
  volume={17},
  number={1},
  pages={86--108},
  year={2013},
  publisher={SAGE Publications},
  doi={10.1177/1029864912467632}
}

@inproceedings{ghosh2021synthesis,
  title={Synthesis of Compositional Animations from Textual Descriptions},
  author={Ghosh, Anindita and Cheema, Noshaba and Oguz, Cennet and Theobalt, Christian and Slusallek, Philipp},
  booktitle={Proceedings of the IEEE/CVF International Conference on Computer Vision (ICCV)},
  pages={1396--1406},
  year={2021},
  doi={10.1109/ICCV48922.2021.00143}
}

@article{braun2006using,
  author  = {Braun, Virginia and Clarke, Victoria},
  title   = {Using thematic analysis in psychology},
  journal = {Qualitative Research in Psychology},
  volume  = {3},
  number  = {2},
  pages   = {77--101},
  year    = {2006},
  doi     = {10.1191/1478088706qp063oa}
}

@book{braun2013successful,
  title={Successful qualitative research: A practical guide for beginners},
  author={Braun, Virginia and Clarke, Victoria},
  year={2013},
  publisher={Sage Publications Ltd}
}

@article{malterud2016sample,
  author  = {Malterud, Kirsti and Siersma, Volkert Dirk and Guassora, Ann Dorrit},
  title   = {Sample Size in Qualitative Interview Studies: Guided by Information Power},
  journal = {Qualitative Health Research},
  volume  = {26},
  number  = {13},
  pages   = {1753--1760},
  year    = {2016},
  doi     = {10.1177/1049732315617444}
}

@article{hennink2022sample,
  author  = {Hennink, Monique and Kaiser, Bonnie N.},
  title   = {Sample Sizes for Saturation in Qualitative Research: A Systematic Review of Empirical Tests},
  journal = {Social Science \& Medicine},
  volume  = {292},
  pages   = {114523},
  year    = {2022},
  doi     = {10.1016/j.socscimed.2021.114523}
}

@inproceedings{wong2021cross,
  title={Cross-replication Reliability - An Empirical Approach to Interpreting Inter-rater Reliability},
  author={Wong, Ka and Paritosh, Praveen and Aroyo, Lora},
  booktitle={Proceedings of the 59th Annual Meeting of the Association for Computational Linguistics and the 11th International Joint Conference on Natural Language Processing (Volume 1: Long Papers)},
  pages={7053--7065},
  year={2021},
  publisher={Association for Computational Linguistics},
  doi={10.18653/v1/2021.acl-long.548}
}

@book{bernstein1967,
  author={Bernstein, Nikolai A.},
  title={The Co-ordination and Regulation of Movements},
  publisher={Pergamon Press},
  address={Oxford},
  year={1967}
}

@inproceedings{robopianist2023,
  author={Zakka, Kevin and Wu, Philipp and Smith, Laura and Gileadi, Nimrod and Howell, Taylor and Peng, Xue Bin and Singh, Sumeet and Tassa, Yuval and Florence, Pete and Zeng, Andy and Abbeel, Pieter},
  title={{RoboPianist}: Dexterous Piano Playing with Deep Reinforcement Learning},
  booktitle={Conference on Robot Learning (CoRL)},
  series={Proceedings of Machine Learning Research},
  volume={229},
  publisher={PMLR},
  year={2023}
}

@inproceedings{qian2025pianomime,
  title={{PianoMime}: Learning a Generalist, Dexterous Piano Player from Internet Demonstrations},
  author={Qian, Cheng and Urain, Julen and Zakka, Kevin and Peters, Jan},
  booktitle={Conference on Robot Learning},
  pages={1194--1215},
  year={2025},
  organization={PMLR}
}

@misc{huang2025pandoradiffusionpolicylearning,
  title={{PANDORA}: Diffusion Policy Learning for Dexterous Robotic Piano Playing},
  author={Huang, Yanjia and Li, Renjie and Tu, Zhengzhong},
  year={2025},
  eprint={2503.14545},
  archivePrefix={arXiv},
  primaryClass={cs.LG},
  url={https://arxiv.org/abs/2503.14545}
}

\end{document}